\documentclass[10pt]{article}
\usepackage{geometry}
\usepackage{xcolor}
\definecolor{graycolor}{gray}{0.9} 
\usepackage{microtype}
\usepackage{setspace} 
\usepackage[utf8]{inputenc}
\usepackage[english]{babel}
\usepackage{times}
\usepackage{array}
\usepackage{soul}
\usepackage{cite}
\usepackage[numbers,sort&compress]{natbib}
\usepackage{natbib}

\usepackage{titlesec} 
\titleformat {\section} [block] {\raggedright \fontsize{10}{10}\selectfont\bfseries} {\thesection. \space} {0pt} {}
\titlespacing {\section} {0pt} {12pt} {6pt}
\titleformat {\subsection} [block] {\raggedright \fontsize{10}{10}\selectfont\itshape} {\thesubsection .\space} {0pt} {}
\titlespacing {\subsection} {0pt} {12pt} {6pt}
\titleformat {\subsubsection} [block] {\raggedright \fontsize{10}{10}\selectfont} {\thesubsubsection .\space} {0pt} {}
\titlespacing {\subsubsection} {0pt} {12pt} {6pt}
\titleformat {\paragraph} [block] {\raggedright \fontsize{10}{10}\selectfont} {} {0pt} {}
\titlespacing {\paragraph} {0pt} {12pt} {6pt}

\usepackage{array} \newcommand{\PreserveBackslash}[1]{\let\temp=\\#1\let\\=\temp}
\newcolumntype{C}[1]{>{\PreserveBackslash\centering}m{#1}}
\newcolumntype{R}[1]{>{\PreserveBackslash\raggedleft}m{#1}}
\newcolumntype{L}[1]{>{\PreserveBackslash\raggedright}m{#1}}
\usepackage{lineno}
\usepackage{tabularx}
\usepackage{colortbl}
\usepackage{graphicx}
\usepackage{float}
\usepackage[export]{adjustbox}
\usepackage{caption}
\usepackage{fancyhdr} 
\usepackage{amsmath,amssymb}
\usepackage{bm}
\setcitestyle{open={[},close={]},citesep={,\!},numbers}

\usepackage{lastpage}
\usepackage{layout}
\usepackage{setspace} 
\usepackage{enumitem}
\usepackage{booktabs}
\usepackage{multirow}
\usepackage{color}
\usepackage{hyperref} 
\hypersetup{
	colorlinks=true,
	linkcolor=blue,
	filecolor=blue,
	urlcolor=black,
	citecolor=cyan,
}

\fancypagestyle{firstpage}{
    \setlength{\headsep}{2.2cm}
    
    \setlength{\footskip}{1.5cm}
    \fancyhf{}
    \lhead{\begin{table}[H]
        \centering
        \begin{tabular}{L{2.5cm}C{10cm}C{3.1cm}R{2cm}}
            \includegraphics[scale=0.035]{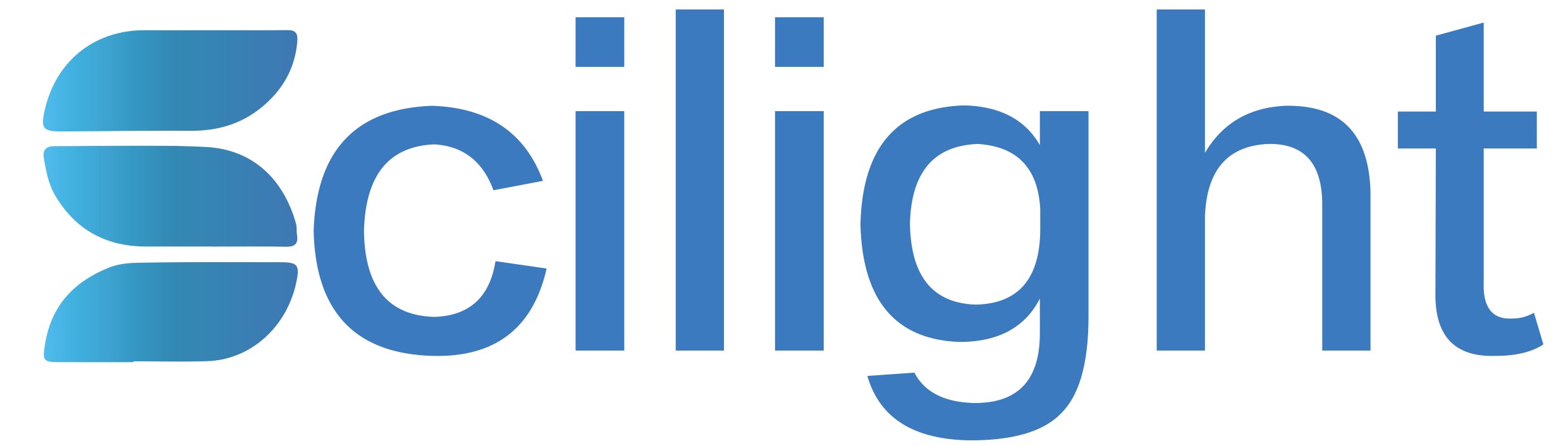} \vspace{-6pt}& \cellcolor{graycolor}\begin{tabular}[c]{@{}c@{}}\textit{International Journal of Gravitation and Theoretical Physics}\\ \href{https://www.sciltp.com/journals/ijgtp}{https://www.sciltp.com/journals/ijgtp}\end{tabular} & \includegraphics[scale=0.012]{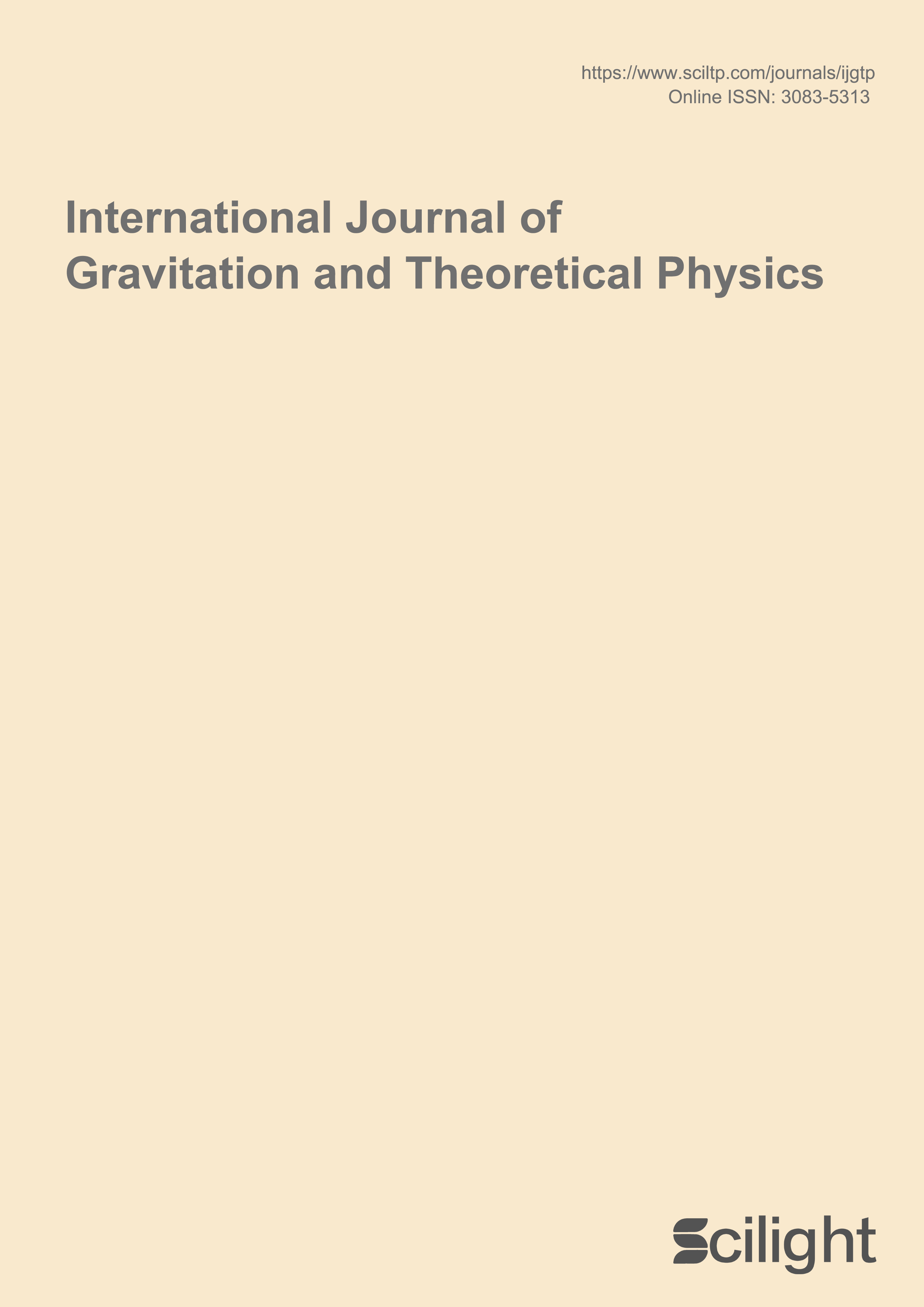} \vspace{-3pt}\\		
        \end{tabular}
        \vspace{-22pt}
    \end{table}}
   
    \fancyfoot[C]{
        \vspace{-1.55cm}
        \begin{table}[H]
            \begin{minipage}[c]{0.15\columnwidth}
                \includegraphics[scale=0.5]{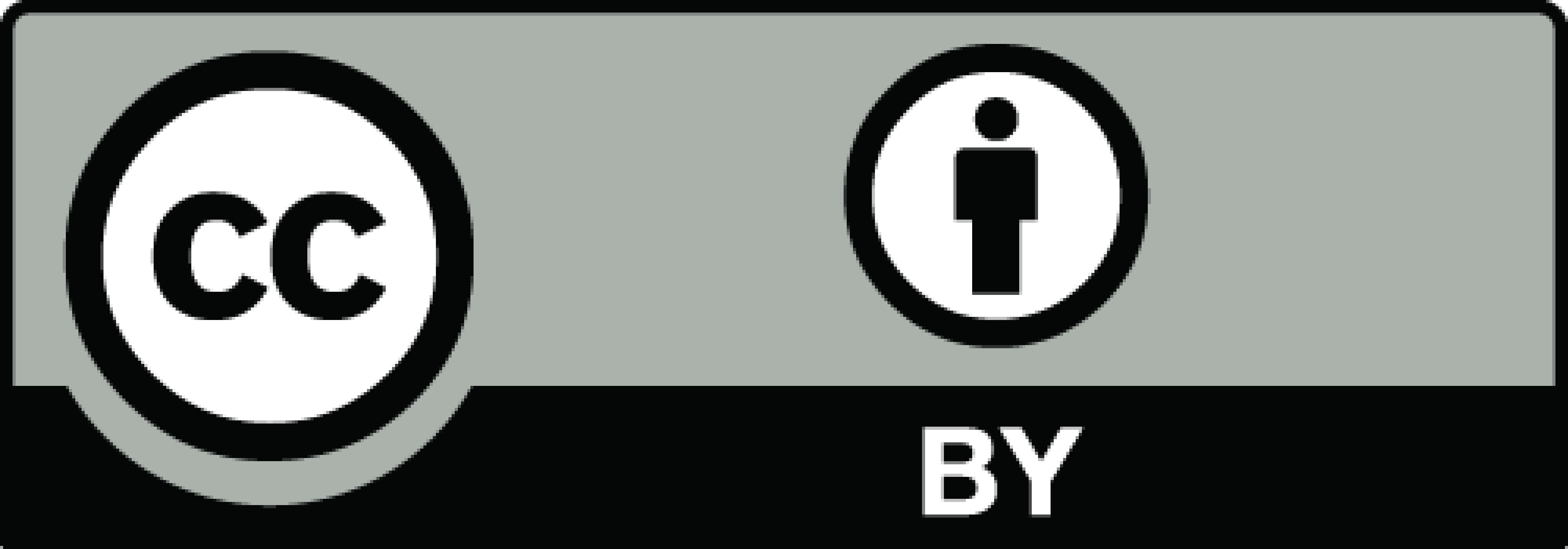} \vspace{1.1pt}
            \end{minipage}
            \hfill
            \begin{minipage}[c]{0.85\columnwidth}
                \scriptsize \textbf{Copyright:} © 2026 by the authors. This is an open access article under the terms and conditions of the Creative Commons Attribution (\mbox{CC BY}) license  (\href{https://creativecommons.org/licenses/by/4.0/}{https://creativecommons.org/licenses/by/4.0/}). \\ \textbf{Publisher’s Note:} Scilight stays neutral with regard to jurisdictional claims in published maps and institutional affiliations.
            \end{minipage}
    \end{table}}
    \vspace{-0.55cm}
}

\begin{document}
\newgeometry{left=2.5cm, right=2.5cm, top=1.8cm, bottom=4cm}
	\thispagestyle{firstpage}
		\nolinenumbers  
   {\noindent \textit{Article}} 
\hfill
\href{https://crossmark.crossref.org/dialog/?doi=xxxx/xxx\&domain=pdf}{
    \includegraphics[height=1.3em]{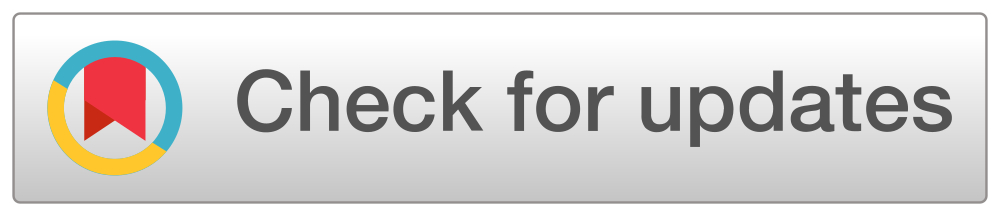}
    \hspace*{-0.28cm}
  }
    \vspace{4pt} \\
	{\fontsize{18pt}{10pt}\textbf{Grey-Body Factors, Absorption Cross Sections, and \\Hawking Radiation of the Bardeen Black Hole}  }
	\vspace{16pt} \\
	{\large Can Ertugay }
	\vspace{6pt}
	 \begin{spacing}{0.9}
		{\noindent \small
			\parbox[t]{0.98\linewidth}{Vocational School of Health Services, Antalya Bilim University, 07190 Antalya, Türkiye; can.ertugay@antalya.edu.tr} \vspace{6pt}\\
		\footnotesize	\textbf{How To Cite}: Ertugay, C. Grey-Body Factors, Absorption Cross Sections, and Hawking Radiation of the Bardeen Black Hole. \emph{International Journal of Gravitation and Theoretical Physics} \textbf{2026}, \emph{2}(4), 2. \href{https://doi.org/10.53941/ijgtp.2026.100023}{https://doi.org/10.53941/ijgtp.2026.100023}}\\
	\end{spacing}

\begin{table}[H]
\noindent\rule[0.15\baselineskip]{\textwidth}{0.5pt} 
\begin{tabular}{lp{12cm}}  
 \small 
  \begin{tabular}[t]{@{}l@{}} 
  \footnotesize  Received: 11 November 2026 \\
  \footnotesize  Revised: 11 December 2026 \\
   \footnotesize Accepted: 14 December 2026 \\
  \footnotesize  Published: 22 December 2026
  \end{tabular} &
  \textbf{Abstract:} Grey-body factors describe what fraction of a wave escapes the black hole's exterior curvature barrier. We calculate them for massless scalar, electromagnetic, and Dirac fields on the Bardeen black hole, interpreting its regularization length as a quantum-correction parameter. For each field, we numerically integrate its radial wave equation outward from the horizon, identify incoming and outgoing waves at large distance, and check that the flux is conserved and the results remain stable when the matching distance is increased. We use the resulting transmission probabilities to calculate absorption cross sections and Hawking emission spectra. As the black hole approaches extremality, its temperature falls and emission in all three fields is suppressed, most strongly for the electromagnetic field. At low frequencies, scalar absorption approaches the horizon-area limit. After matching the field counts, the earlier WKB calculation reproduces the overall scale of our rates in most cases, but differs by about ten percent for Dirac emission near extremality. 
\\
\\
  & 
\\
  & 
\end{tabular}
\noindent\rule[0.15\baselineskip]{\textwidth}{0.5pt} 
\end{table}

	\section{Introduction}

Black-hole radiation is not observed at infinity as an ideal blackbody spectrum. Outgoing quanta must propagate through the curvature-generated potential outside the horizon, and only a frequency- and angular-momentum-dependent fraction reaches a distant observer. These transmission probabilities, commonly called Grey-body factors, determine both partial-wave absorption and the Hawking flux measured at infinity \cite{Hawking1975,Unruh1976,Page1976}. Their frequency dependence makes them useful for distinguishing changes in the horizon's thermal state from changes in wave propagation through the exterior geometry. The low-frequency behavior also connects scattering calculations to general results on black-hole absorption cross sections \cite{DasGibbonsMathur1997}.

The Bardeen spacetime is a regular, asymptotically flat black-hole geometry, originally introduced as a nonsingular model \cite{Bardeen1968}. Nicolini, Spallucci, and Wondrak derived a regular metric of Bardeen form from a string-inspired approach based on T-duality (or path-integral duality) \cite{NicoliniSpallucciWondrak2019}. In this approach, the duality introduces a zero-point length that regularizes the short-distance gravitational potential; the resulting mass profile gives the Bardeen lapse, with this length taking the place of the magnetic-charge parameter. We adopt this metric interpretation and treat $\ell_0$ as the quantum-correction length. Konoplya, Ovchinnikov, and Ahmedov subsequently used the same interpretation to study quasinormal modes and Hawking emission \cite{Konoplya:2023ahd}.

Earlier direct numerical scalar absorption calculations on the same Bardeen geometry were given by Macedo and Crispino \cite{Macedo2014}, including the horizon-area limit and high-frequency capture behavior, and further discussed together with scalar scattering by Macedo, Crispino, and de Oliveira \cite{Macedo2016}. Huang et al.\ studied numerical Dirac absorption and Hawking emission \cite{Huang2015}. Thus neither scalar absorption nor numerical Dirac emission on this geometry is new here. Our contribution is a common direct-scattering treatment of three test-field sectors and a quantitative comparison of integrated numerical and WKB powers.

\textls[-15]{Grey-body factors have already been examined for the Bardeen metric and related regular geometries, so the present work is not intended as the first study of transmission in this family. Rincón and Santos analyzed perturbations and scattering in regular metrics generalizing the Bardeen and Hayward solutions, including Bardeen absorption results obtained with a transfer-matrix treatment \cite{RinconSantos2020}. Dey and Chakrabarti studied electromagnetic and gravitational scattering for a Bardeen--de Sitter background using a WKB approach \cite{DeyChakrabarti2019}. These works address related but distinct geometries and perturbation problems; in particular, the de Sitter background has different asymptotic boundary conditions from the asymptotically flat spacetime considered here. The present work calculates the scattering of minimally coupled test fields on the Bardeen metric with $\ell_0$ interpreted as a quantum-correction length.}

Our aim is to provide a complementary direct-scattering calculation for the static, asymptotically flat Bardeen metric, covering scalar, electromagnetic, and massless Dirac test fields. Instead of inferring the transmission probability from a barrier-top expansion, we integrate the radial wave equations from the horizon to an asymptotic matching region and extract the incoming and outgoing amplitudes there. We then use these same numerical Grey-body factors to calculate partial-wave absorption cross sections, frequency-resolved Hawking energy spectra, and integrated powers. Flux conservation, stability under changes in the matching radius, and agreement with Schwarzschild emission benchmarks provide independent checks of the numerical results.

After matching field counts, the WKB calculation generally captures the scale of the integrated rates, but its Dirac estimate at $\ell_0/M=0.7$ differs from direct numerical integration by about $10\%$.

We consider minimally coupled massless test fields on a fixed Bardeen background; the electromagnetic channel is a test Maxwell field. We hold the ADM mass fixed, set $M=1$ in the numerical work, and vary the dimensionless quantum-correction parameter $q=\ell_0/M$ from the Schwarzschild limit to a near-extremal value. Backreaction, massive-particle thresholds, and an evolving evaporation history are left for future study.

The results show that the transmission barriers change moderately, but the emitted power falls sharply near extremality because the temperature decreases and the field-dependent transmissions are also modified. Electromagnetic emission is suppressed most strongly; scalar absorption retains its horizon-area limit at low frequency, whereas electromagnetic absorption vanishes and Dirac absorption approaches a finite value at fixed nonextremal background. The paper is organized as follows. Section~\ref{sec:geometry} introduces the metric and test-field equations. Section~\ref{sec:methods} describes the numerical scattering procedure and defines the observables. Section~\ref{sec:greybody} presents the transmission factors and absorption cross sections, and Section~\ref{sec:hawking} discusses the Hawking spectra and integrated powers. We conclude in Section~\ref{sec:conclusion}.

\section{Geometry and Field Equations}
\label{sec:geometry}
Here the Bardeen black hole is considered not as a solution of the non-linear electrodynamics, but in the context of quantum corrections originating from the T-duality \cite{NicoliniSpallucciWondrak2019}. Gravitational perturbations of the Bardden black hole in this context have been studied recently in \cite{Lutfuoglu:2026etg}.

The line element is
\begin{equation}
 ds^2=-f(r)\,dt^2+\frac{dr^2}{f(r)}+r^2d\Omega_2^2,
\end{equation}
with
\begin{equation}
 f(r)=1-\frac{2Mr^2}{(r^2+\ell_0^2)^{3/2}}.
 \label{eq:lapse}
\end{equation}

Here $M$ is the ADM mass and $\ell_0$ is the regularization length, interpreted as a quantum-correction parameter following Ref.~\cite{NicoliniSpallucciWondrak2019}. We use natural units and set $M=1$ in the numerical calculation. The outer horizon $r_+$ is the largest root of $f(r_+)=0$. The extremal conditions $f(r_{\rm ext})=f'(r_{\rm ext})=0$ give
\begin{equation}
 \frac{\ell_{0,\rm ext}}{M}=\frac{4}{3\sqrt{3}}\simeq0.76980036,\qquad
 \frac{r_{\rm ext}}{M}=\frac{4\sqrt{2}}{3\sqrt{3}}.
 \label{eq:extremal}
\end{equation}

\begin{figure}[H]
\centering
\includegraphics[width=0.96\textwidth]{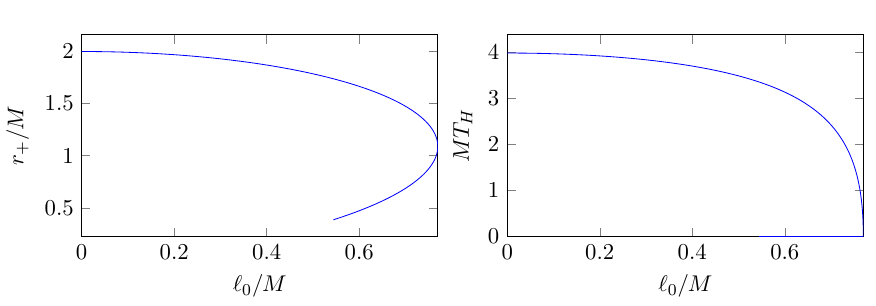}
\caption{Outer horizon radius and Hawking temperature versus the deformation scale. The extremal endpoint is $\ell_{0,\rm ext}/M=0.76980036$, where $T_H=0$. At the extremal point, the inner and outer horizons merge, as can be seen on the left panel. In the right panel only, the vertical-axis tick values should be multiplied by $10^{-2}$.} \label{fig:geometry}
\end{figure}

The Hawking temperature is
\begin{equation}
 T_H=\frac{f'(r_+)}{4\pi}
 =\frac{Mr_+(r_+^2-2\ell_0^2)}{2\pi(r_+^2+\ell_0^2)^{5/2}}.
 \label{eq:temperature}
\end{equation}
Examples of the metric function and Hawking temperature are shown in Fig. \ref{fig:geometry}.

Introducing the tortoise coordinate by $dr_*/dr=f^{-1}$, each field reduces to a one-dimensional equation,
\begin{equation}
 \frac{d^2\Psi}{dr_*^2}+\left[\omega^2-V(r)\right]\Psi=0.
 \label{eq:master}
\end{equation}

For a minimally coupled massless scalar and for a Maxwell test field, respectively, the effective potentials are
\begin{align}
 V_{\ell}^{\rm sc}(r)&=f(r)\left[\frac{\ell(\ell+1)}{r^2}+\frac{f'(r)}{r}\right],
 &&\ell=0,1,\ldots,\\
 V_{\ell}^{\rm em}(r)&=f(r)\frac{\ell(\ell+1)}{r^2},
 &&\ell=1,2,\ldots .
 \label{eq:boson_potentials}
\end{align}

\begin{figure}[H]
\centering
\includegraphics[width=0.96\textwidth]{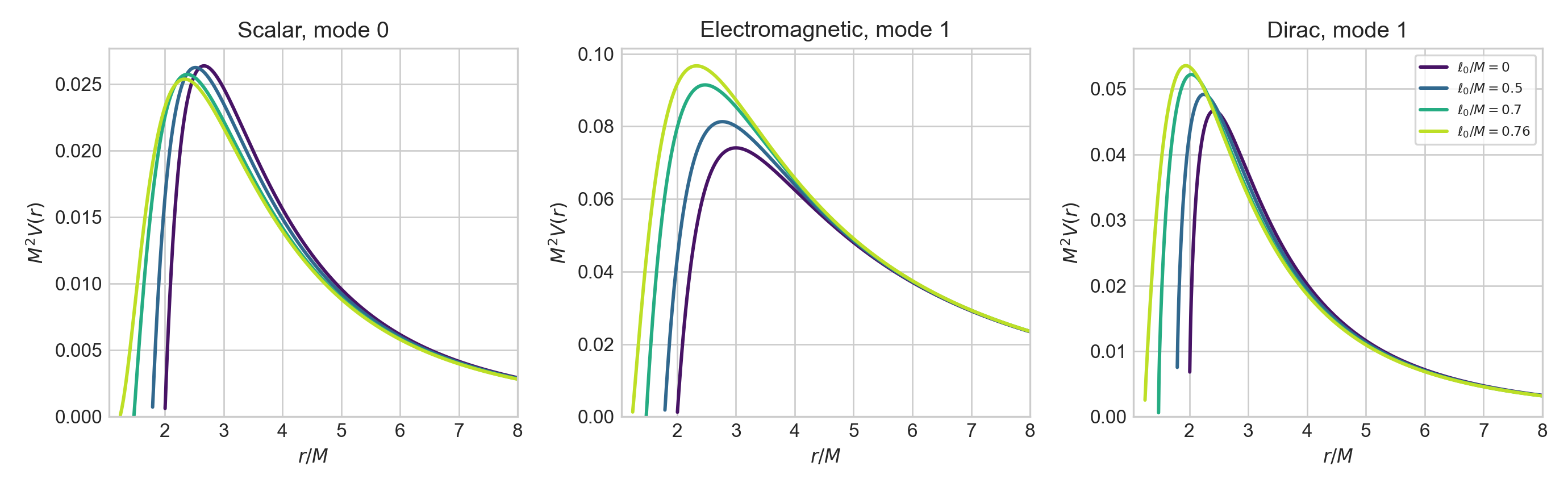}
\caption{Representative effective potentials for the scalar $\ell=0$, electromagnetic $\ell=1$, and Dirac $\kappa=1$ channels at four values of $\ell_0/M$. The horizon is the left endpoint of each curve. The barrier shapes change moderately, while their locations and heights shift with the deformation.} \label{fig:potentials}
\end{figure}

For a massless Dirac field, the two supersymmetric partner potentials are
\begin{align}
 V_{\kappa}^{\pm}(r)&=W_{\kappa}^2\pm\frac{dW_{\kappa}}{dr_*},\\
 W_{\kappa}(r)&=\frac{\kappa\sqrt{f(r)}}{r},\qquad \kappa=1,2,\ldots .
 \label{eq:dirac_potential}
\end{align} Examples of effective potentials for various fields are represented in Fig. \ref{fig:potentials}.

The partners have the same transmission probabilities. We therefore solve the $+$ potential and label its angular channels by $\kappa$.

\vspace{-6pt}

\vspace{-20pt}

\vspace{-24pt}
\section{Numerical Method and Scattering Observables}
\label{sec:methods}

At the horizon we impose a unit-amplitude ingoing wave, $\Psi\sim e^{-i\omega r_*}$. At large radius the solution is decomposed as
\begin{equation}
 \Psi\sim A_{\rm in}e^{-i\omega r_*}+A_{\rm out}e^{i\omega r_*},
\end{equation}
so the grey-body factor is
\begin{equation}
 \Gamma(\omega)=\frac{1}{|A_{\rm in}|^2}.
 \label{eq:gbf}
\end{equation}

\textls[-20]{For each frequency and angular mode, we start just outside the outer horizon, at $r=r_++\delta$ with $\delta=\max(10^{-7}r_+,16\,\mathrm{ulp}(r_+))$, and impose the near-horizon ingoing-wave data $\Psi=1$ and $d\Psi/dr_*=-i\omega$. We then integrate the equivalent first-order system outward in the tortoise coordinate, evolving both the radius and the real and imaginary parts of the wave and its derivative. We use the adaptive eighth-order explicit Runge-Kutta method with relative and absolute tolerances $2\times10^{-9}$ and $2\times10^{-11}$, respectively, and a maximum step $\min(1.5M,\pi/(8\omega))$. The integration stops at $r_{\rm match}=\max[100M,24(n+1)/\omega]$, where $n=\ell$ for scalar and electromagnetic fields and $n=\kappa-1$ for the Dirac field. For more details on application of this numerical method, see \cite{Tan:2026vif,Tan:2026itp,Lutfuoglu:2026zxj,Lutfuoglu:2026vcr,Skvortsova:2026mwz} and a recent review \cite{Konoplya:2026qql}.}

At this radius, we project the numerical wave and its derivative onto incoming and outgoing Riccati--Hankel solutions of order $n$, which retain the leading centrifugal contribution to the asymptotic potential. Solving this two-component matching system gives $A_{\rm in}$ and $A_{\rm out}$; the unit incident-horizon normalization then yields $\Gamma=1/|A_{\rm in}|^2$ and $\mathcal R=|A_{\rm out}/A_{\rm in}|^2$. Thus the extraction accounts for the residual centrifugal tail instead of treating the wave as a plane wave at finite radius. The transmission and reflection probabilities satisfy $|\Gamma+\mathcal R-1|<3.6\times10^{-9}$ over the sampled calculations, and increasing the matching radius changes the tested transmission probabilities by less than $5\times10^{-4}$.

For efficiency, channels with angular number greater than one are set to zero only below $\omega M=0.08\sqrt{M^2V_{\rm max}}$, a deeply sub-barrier region where their contribution to the plotted total cross sections and integrated powers is negligible. Direct checks at the cutoff for modes $2$, $4$, and $8$ give a largest transmission of $3.9\times10^{-8}$, for the Dirac $\kappa=2$ channel in the Schwarzschild limit; the higher sampled angular channels are still more suppressed. The dominant scalar, electromagnetic, and Dirac channels are integrated directly over the full frequency grid. The summed quantities include modes through $\ell=8$ or $\kappa=8$ and use $0.002\le M\omega\le1.2$.

For scalar waves, the absorption cross section is
\begin{equation}
 \sigma_{\rm sc}(\omega)=\frac{\pi}{\omega^2}\sum_{\ell=0}^{\ell_{\rm max}}(2\ell+1)\Gamma_{\ell}^{\rm sc}(\omega).
 \label{eq:sigma_scalar}
\end{equation}
\begin{samepage}

For electromagnetic waves we quote the unpolarized cross section per incident photon, and for a two-state spin-$1/2$ species we use
\begin{align}
 \sigma_{\rm em}(\omega)&=\frac{\pi}{\omega^2}\sum_{\ell=1}^{\ell_{\rm max}}(2\ell+1)\Gamma_{\ell}^{\rm em}(\omega),\\
 \sigma_{\rm D}(\omega)&=\frac{\pi}{\omega^2}\sum_{\kappa=1}^{\kappa_{\rm max}}2\kappa\,\Gamma_{\kappa}^{\rm D}(\omega).
 \label{eq:sigma_spin}
\end{align}
\end{samepage}

The Hawking energy spectra are computed from the same numerically determined transmissions:
\begin{align}
 \frac{d^2E_{\rm sc}}{dt\,d\omega}&=\frac{1}{2\pi}\sum_{\ell}(2\ell+1)\frac{\omega\Gamma_{\ell}^{\rm sc}}{e^{\omega/T_H}-1},\\
 \frac{d^2E_{\rm em}}{dt\,d\omega}&=\frac{1}{2\pi}\sum_{\ell}2(2\ell+1)\frac{\omega\Gamma_{\ell}^{\rm em}}{e^{\omega/T_H}-1},\\
 \frac{d^2E_{\rm D}}{dt\,d\omega}&=\frac{1}{2\pi}\sum_{\kappa}4\kappa\frac{\omega\Gamma_{\kappa}^{\rm D}}{e^{\omega/T_H}+1}.
 \label{eq:hawking_spectra}
\end{align}

The factor of two in the electromagnetic expression counts the two photon polarizations. The factor $2\kappa=2j+1$ counts angular states for one helicity degree of freedom. A two-state species therefore requires $4\kappa$, as used here, and a full four-state Dirac field requires $8\kappa$ and has twice the displayed spectral power. Absorption cross sections are normalized per incident particle and are not multiplied by these emission state counts. Integrated powers are $P=\int_0^\infty(d^2E/dt\,d\omega)\,d\omega$.

\section{Grey-Body Factors and Absorption}
\label{sec:greybody}

\textls[-15]{The higher potential barriers lead to stronger reflection and smaller grey-body factors. Naturally, higher multipole numbers $\ell$ strongly suppress grey-body factors, while the quantum parameters influence them relatively softly.}

\begin{figure}[H]
\centering
\includegraphics[width=0.98\textwidth]{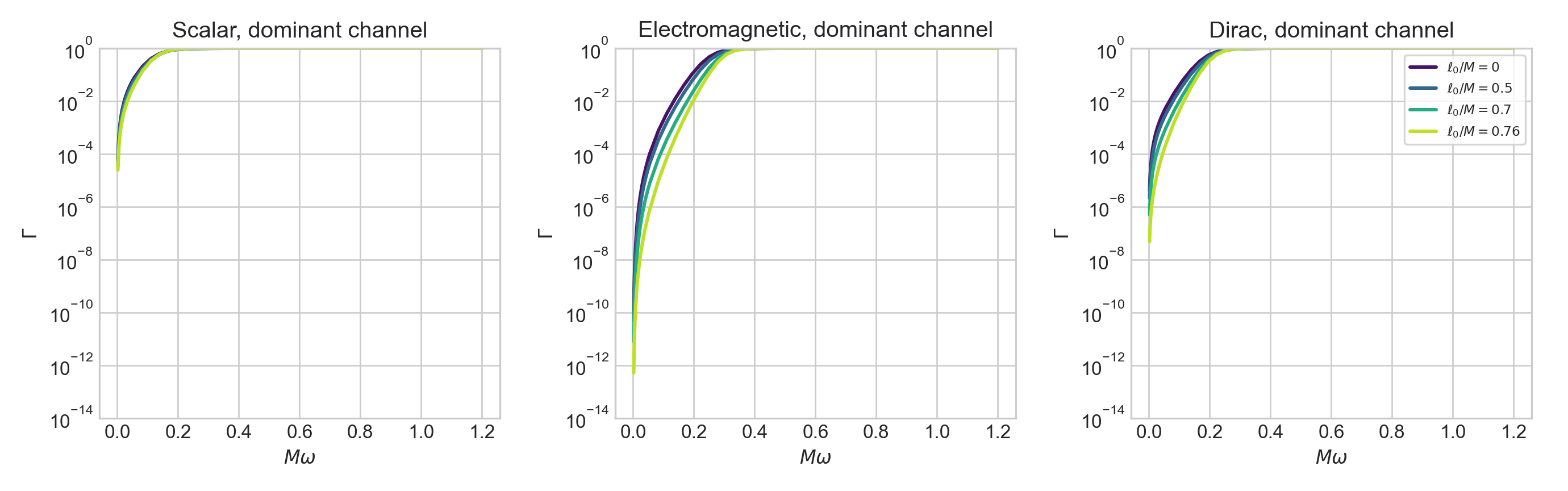}
\caption{Numerically integrated grey-body factors for the dominant scalar $\ell=0$, electromagnetic $\ell=1$, and Dirac $\kappa=1$ channels. Each curve is obtained by directly integrating the radial scattering equation.}
\label{fig:greybody}
\end{figure}

Figure~\ref{fig:greybody} shows the dominant transmission channel in each sector. All approach unit transmission at high frequency. The half-transmission frequency rises from $M\omega_{1/2}=0.123$ to $0.128$ for the scalar $s$ wave, from $0.254$ to $0.298$ for the electromagnetic dipole, and from $0.189$ to $0.214$ for the lowest Dirac channel as $\ell_0/M$ increases from zero to $0.76$. Thus the effective barriers become less transparent over the displayed range, with the largest threshold shift in the electromagnetic sector.

\vspace{-12pt}

\begin{figure}[H]
\centering
\includegraphics[width=0.98\textwidth]{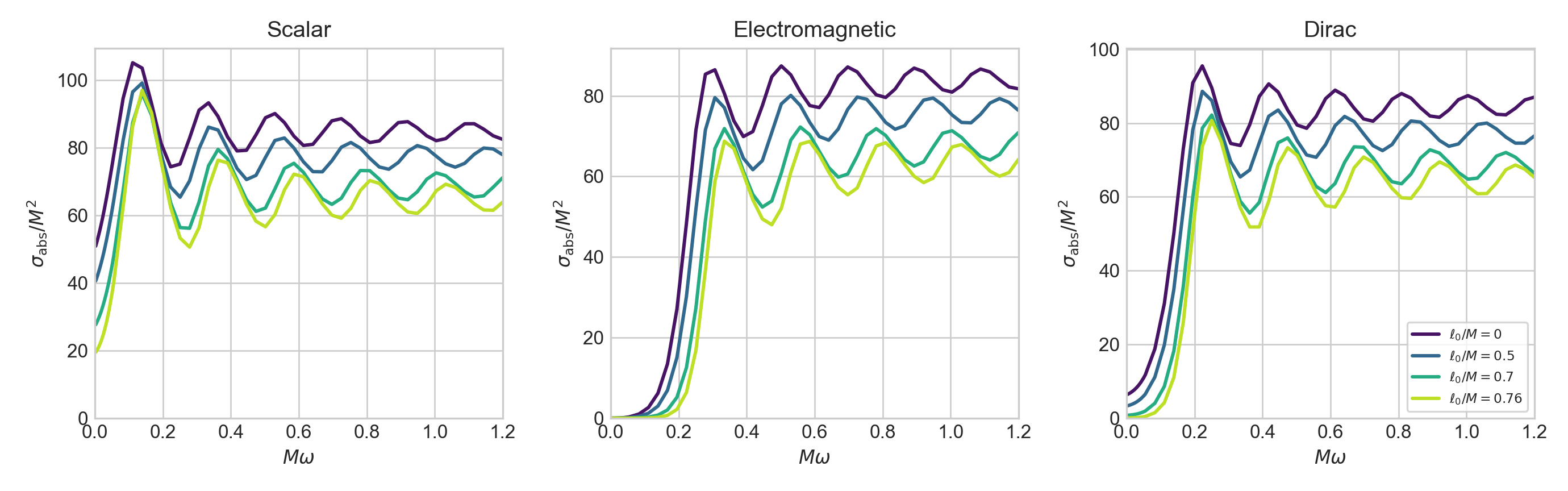}
\caption{Total absorption cross sections summed over the included partial waves. The scalar low-frequency limit follows the horizon area. At fixed nonextremal background, Dirac absorption has a finite low-frequency limit, whereas electromagnetic absorption vanishes, while all three cross sections trend toward their high-frequency geometric-optics regime.}
\label{fig:absorption}
\end{figure}

The partial-wave absorption cross sections are shown in Figure~\ref{fig:absorption}. For the scalar field the low-frequency limit is the horizon area, $\sigma_{\rm sc}\to4\pi r_+^2$, as expected for a minimally coupled massless scalar. At the smallest sampled frequency, $M\omega=0.002$, the ratio to the horizon area lies between $1.0130$ and $1.0135$ across the four geometries. At fixed nonextremal background, the Dirac cross section approaches a finite nonzero limit \cite{Unruh1976}, whereas electromagnetic absorption vanishes as $\omega\to0$; at higher frequencies the partial-wave sums trend toward the common geometric-optics scale, with a deformation-dependent reduction in the capture area.


\vspace{-24pt}
\section{Hawking Spectra and Integrated Powers}
\label{sec:hawking}

Here we imply that the temperature of the black hole does not change between emission of two consequent particles. Thus, the temperature changes in adiabatic way.

\begin{figure}[H]
\centering
\includegraphics[width=0.96\textwidth]{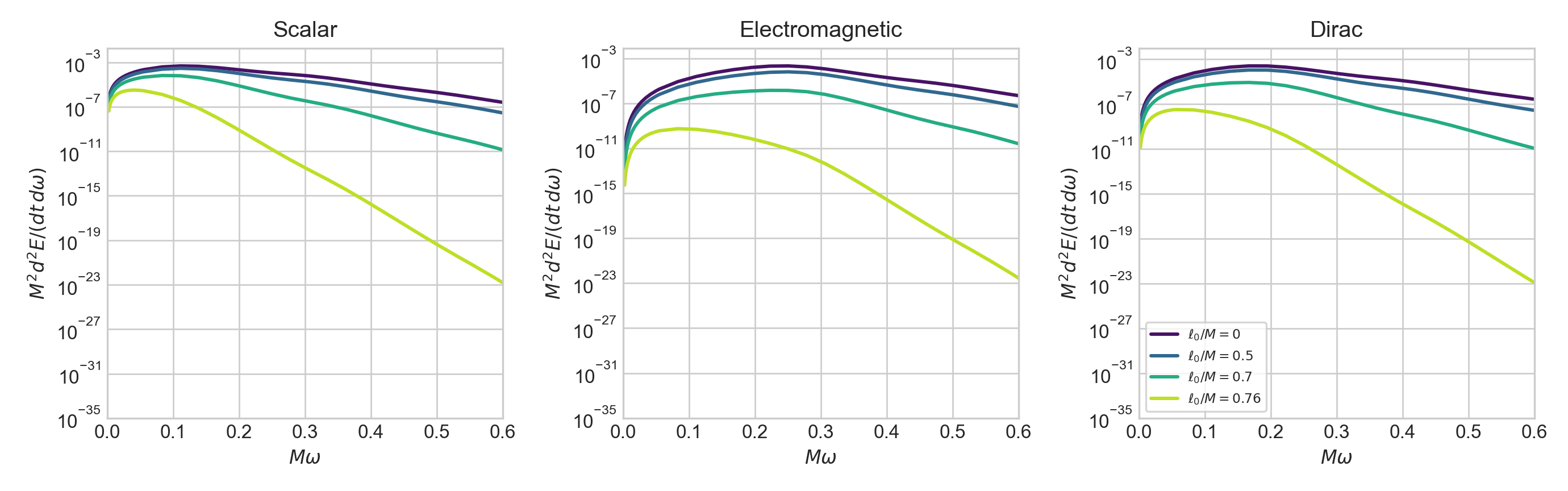}
\caption{Hawking energy-emission spectra for one scalar field, one Maxwell field, and one helicity degree of freedom of a massless spin-$1/2$ field. The Dirac panel is retained per helicity: multiply it by two for the two-state spectrum defined in Equation~\eqref{eq:hawking_spectra}, or by four for the full four-state Dirac field. The spectra use the direct numerical grey-body factors and the Bose--Einstein or Fermi--Dirac occupation factor.}
\label{fig:emission}
\end{figure}

The emission spectra in Figure~\ref{fig:emission} decrease rapidly as the black hole approaches extremality. The temperature drops from $MT_H=0.03979$ in the Schwarzschild limit to $MT_H=0.01147$ at $\ell_0/M=0.76$. This cooling shifts the spectra to lower frequencies, while the grey-body-factor deformation additionally suppresses the low-frequency electromagnetic and Dirac channels.

Table~\ref{tab:geometry} lists the representative backgrounds and Table~\ref{tab:powers} gives the integrated energy powers. The Schwarzschild values are $M^2P_{\rm sc}=7.398\times10^{-5}$, $M^2P_{\rm em}=3.363\times10^{-5}$, and $M^2P_{\rm D,2h}=8.171\times10^{-5}$ (and $M^2P_{\rm D,4h}=1.6342\times10^{-4}$). They agree with Page's values at the sub-percent level, providing an independent normalization check on the scattering and degeneracy conventions \cite{Page1976}.

\textls[10]{Relative to the Schwarzschild row, the $\ell_0/M=0.76$ powers are suppressed to $2.80\times10^{-3}$ for the scalar, $1.67\times10^{-6}$ for the electromagnetic field, and $7.25\times10^{-5}$ for a four-state Dirac field. The stronger photon suppression is consistent with the larger upward shift in its half-transmission frequency. The result therefore cannot be attributed to cooling alone: the thermal decrease is amplified by the field-dependent change in the transmission probabilities.}

\vspace{-32pt}
\begin{table}[H]
\centering
\caption{Representative Bardeen geometries. All quantities are dimensionless in units $M=1$.}
\newcolumntype{c}{>{\centering\arraybackslash}X}
\begin{tabularx}{\textwidth}{cccc} 
\toprule
$\boldsymbol{\ell_0/M}$ & $\boldsymbol{r_+/M}$ & $\boldsymbol{MT_H}$ & $\boldsymbol{\ell_0/\ell_{0,\rm ext}}$ \\
\midrule
0.00 & 2.000000 & $3.978874\times10^{-2}$ & 0.0000 \\
0.50 & 1.785968 & $3.484168\times10^{-2}$ & 0.6495 \\
0.70 & 1.474360 & $2.418822\times10^{-2}$ & 0.9093 \\
0.76 & 1.237558 & $1.147382\times10^{-2}$ & 0.9873 \\
\bottomrule
\end{tabularx}
\label{tab:geometry}
\end{table}
\vspace{-20pt}

\begin{table}[H]
\centering
\caption{Integrated Hawking powers in units $M^{-2}$ for one real scalar field, one Maxwell field, one two-state massless spin-$1/2$ species, and the corresponding four-state Dirac field.}
\newcolumntype{c}{>{\centering\arraybackslash}X}
\begin{tabularx}{\textwidth}{ccccc} 
\toprule
$\boldsymbol{\ell_0/M}$ & $\boldsymbol{M^2P_{\rm sc}}$ & $\boldsymbol{M^2P_{\rm em}}$ & $\boldsymbol{M^2P_{\rm D,2h}}$ & $\boldsymbol{M^2P_{\rm D,4h}}$ \\
\midrule
0.00 & $7.397936\times10^{-5}$ & $3.362984\times10^{-5}$ & $8.171066\times10^{-5}$ & $1.634213\times10^{-4}$ \\
0.50 & $3.967493\times10^{-5}$ & $9.642019\times10^{-6}$ & $3.332456\times10^{-5}$ & $6.664910\times10^{-5}$ \\
0.70 & $7.463451\times10^{-6}$ & $2.349193\times10^{-7}$ & $2.389844\times10^{-6}$ & $4.779688\times10^{-6}$ \\
0.76 & $2.071537\times10^{-7}$ & $5.622648\times10^{-11}$ & $5.926840\times10^{-9}$ & $1.185368\times10^{-8}$ \\
\bottomrule
\end{tabularx}
\label{tab:powers}
\end{table}



\subsection{Comparison of Numerical and WKB Hawking Emission Rates}

Reference~\cite{Konoplya:2023ahd} reports integrated Maxwell and Dirac emission rates obtained from WKB grey-body factors, using sixth-order WKB for the Maxwell field and third-order WKB for the Dirac field. It does not give a scalar integrated power, so the comparison below is restricted to the two shared channels and to the common deformation values $q=\ell_0/M=0$, $0.5$, and $0.7$. The powers are shown in the common dimensionless form $M^2P$. Comparison of direct numerical integrated powers with the WKB rates is demonstrated in Table \ref{tab:wkb_comparison}.

\vspace{-6pt}
\begin{table}[H]
\centering
\caption{Comparison of direct numerical integrated powers with the WKB rates of Ref.~\cite{Konoplya:2023ahd}. All entries are $M^2P$. The final column is $100(P_{\rm WKB}-P_{\rm num})/P_{\rm num}$.}
\label{tab:wkb_comparison}
\newcolumntype{C}{>{\centering\arraybackslash}X}
\begin{tabularx}{\textwidth}{ccCCC} 
\toprule
$\boldsymbol{q}$ & \textbf{Channel} & \textbf{Direct Numerical} & \textbf{Ref.}~\cite{Konoplya:2023ahd}\textbf{, Published} & $\boldsymbol{\Delta P/P_{\rm num}\ (\%)}$ \\
\midrule
0.0 & Maxwell & $3.362984\times10^{-5}$ &  $3.41888\times10^{-5}$ & $+1.66$ \\
0.0 & Dirac & $1.634213\times10^{-4}$ &  $1.65617\times10^{-4}$ & $+1.34$ \\
0.5 & Maxwell & $9.642019\times10^{-6}$ &  $9.79308\times10^{-6}$ & $+1.57$ \\
0.5 & Dirac & $6.664910\times10^{-5}$ &  $6.68670\times10^{-5}$ & $+0.33$ \\
0.7 & Maxwell & $2.349193\times10^{-7}$ & $2.34517\times10^{-7}$ & $-0.17$ \\
0.7 & Dirac & $4.779688\times10^{-6}$ &  $4.30004\times10^{-6}$ & $-10.04$ \\
\bottomrule
\end{tabularx}%
\end{table}

For the Dirac comparison, Ref.~\cite{Konoplya:2023ahd} already uses the full four-state multiplicity, so its published powers are compared directly with the corrected four-state results in Table~\ref{tab:powers}. The first column gives $q$, the second identifies the field, the third gives our integrated numerical power, and the fourth gives the published WKB power. The fifth repeats that power to make explicit that no multiplicity conversion is applied. The final column \textls[-15]{gives the signed relative difference, $100(P_{\rm WKB}-P_{\rm num})/P_{\rm num}$. With these conventions, the Maxwell powers agree within $1.7\%$ at all three points. The Dirac powers differ by $1.4\%$ at $q=0$ and $0.3\%$ at $q=0.5$, but by $10.04\%$ at $q=0.7$. Thus WKB generally reproduces the overall scale of the rates, but can produce noticeable, field-dependent errors near extremality.}

Ref.~\cite{Konoplya:2023ahd} uses a lower WKB order for Dirac transmission, whereas our calculation directly integrates the radial scattering equations and checks flux conservation and matching-radius convergence. The comparison supports using the direct numerical rates as the primary quantitative results, with WKB providing a useful estimate of the overall scale and trend; its accuracy depends on the field and deformation.

\section{Conclusions}
\label{sec:conclusion}

We have computed grey-body factors for scalar, electromagnetic, and massless Dirac test fields on the Bardeen geometry using direct numerical scattering, with its regularization length interpreted as a quantum-correction parameter. The scattering calculation is checked by flux conservation, by convergence under increased asymptotic matching radius, and by agreement of the Schwarzschild-limit integrated powers with Page's benchmarks. The scalar absorption cross section approaches the horizon area at low frequency, while Dirac absorption approaches a finite value at fixed nonextremal background and electromagnetic absorption vanishes.

As the regularization length approaches its extremal value, all integrated Hawking powers decrease sharply. The effect is most pronounced for electromagnetic emission, followed by the four-state Dirac channel; scalar emission is comparatively less suppressed. The Bardeen deformation changes both the scattering barriers and the horizon temperature, and their combined effect produces a substantial spin dependence in the radiation near extremality. Future work can extend the frequency range and partial-wave sums and include massive-particle thresholds and backreaction.

The WKB estimates generally reproduce the overall scale and trend of the emission rates, but the Dirac result near extremality differs from direct integration by about $10\%$, showing that the approximation can lead to noticeable errors in some channels.


		\section*{Funding}
This research received no external funding.
 
		\section*{Data Availability Statement}
Not applicable.

		\section*{Conflicts of Interest}
The authors declare no conflict of interest.

\section*{Use of AI and AI-Assisted Technologies}
During the preparation of this work, the author used ChatGPT to assist in preparing the LaTeX manuscript and verifying the results. After using this service, the author reviewed and edited the content as needed and takes full responsibility for the content of the published article.

	\small
	\bibliographystyle{scilight}

	

\end{document}